\documentclass[conference]{IEEEtran}
\IEEEoverridecommandlockouts
\usepackage[T1]{fontenc}
\usepackage{newunicodechar}
\newunicodechar{–}{\textendash}
\newunicodechar{’}{\textquoteright}
\newunicodechar{×}{\ensuremath{\times}}
\usepackage{cite}
\usepackage{amsmath,amssymb,amsfonts,amsthm}
\usepackage{graphicx}
\usepackage{textcomp,xcolor}
\usepackage{tikz}
\usetikzlibrary{arrows.meta,positioning,calc}
\usepackage{subcaption}
\usepackage{algorithm}
\usepackage[noend]{algpseudocode}
\usepackage{siunitx,makecell,gensymb,multirow,verbatim,romannum}
\usepackage{stfloats}
\usepackage[hidelinks]{hyperref}
\graphicspath{{figures/}}
\newcommand{\IEEEtablefit}[1]{{\footnotesize #1}}
\newcommand{\IEEEfinishfloats}{%
  \clearpage\raggedbottom
  \makeatletter
  \csname @colroom\endcsname=\csname @colht\endcsname
  \vsize=\csname @colht\endcsname
  \makeatother}

\providecommand{\Description}[1]{}
\def\myname{Aqua}
\hypersetup{pdftitle={Aqua: A Linear-Time Fast Reroute Framework for Satellite Networks},pdfauthor={}}
\begin{document}
\title{\myname{}: A Linear-Time Fast Reroute Framework for Satellite Networks 
\thanks{This work was supported by the Shanghai Municipal
Commission of Economy and Informatization under Project
No.~2025-GZL-RGZN-01006.
\textsuperscript{*}Corresponding author: Kun Qiu
(e-mail: qkun@fudan.edu.cn).}
}




\author{
\IEEEauthorblockN{1\textsuperscript{st} Chiyi Lin}
\IEEEauthorblockA{
\textit{} \\
\textit{Fudan University} \\
Shanghai, China \\
lincy25@m.fudan.edu.cn 
}
\and
\IEEEauthorblockN{2\textsuperscript{nd} Jifeng Jin}
\IEEEauthorblockA{
\textit{} \\
\textit{Shanghai Spacesail Technologies Co., Ltd.} \\
Shanghai, China \\
jifeng.jin@spacesail.net
}
\and
\IEEEauthorblockN{3\textsuperscript{rd} Cheng Zou}
\IEEEauthorblockA{
\textit{} \\
\textit{Shanghai Spacesail Technologies Co., Ltd.} \\
Shanghai, China \\
cheng.zou@spacesail.net
}
\and
\IEEEauthorblockN{4\textsuperscript{th} Wenhao Liu}
\IEEEauthorblockA{
\textit{} \\
\textit{Fudan University} \\
Shanghai, China \\
liuwh23@m.fudan.edu.cn
}
\and
\IEEEauthorblockN{5\textsuperscript{th} Jin Zhao}
\IEEEauthorblockA{
\textit{} \\
\textit{Fudan University} \\
Shanghai, China \\
jzhao@fudan.edu.cn
}
\and
\IEEEauthorblockN{6\textsuperscript{th} Yue Gao}
\IEEEauthorblockA{
\textit{} \\
\textit{Fudan University} \\
Shanghai, China \\
gao.yue@fudan.edu.cn
}
\and
\IEEEauthorblockN{7\textsuperscript{th} Kun Qiu\textsuperscript{*}}
\IEEEauthorblockA{
\textit{} \\
\textit{Fudan University} \\
Shanghai, China \\
qkun@fudan.edu.cn
}
}

\maketitle
\begin{abstract}
Large-scale low Earth orbit (LEO) satellite networks require fast rerouting to maintain reliable communication under inter-satellite link (ISL) failures. Efficient recovery path computation remains challenging, as conventional shortest path algorithms incur high query latency and backup path methods require expensive initialization. We propose \myname{}, a fast reroute framework that uses the Phase-Based Fast Rerouting (PB-FRR) algorithm to compute recovery paths in $O(N)$ time. PB-FRR exploits satellite phase information to precompute routing costs and reconstruct recovery paths using stored predecessors. Experiments across seven constellations under different failure ratios show a mean relative error (MRE) averaging $4.89\%$ relative to Dijkstra's shortest paths. The mean precomputation and query times for each constellation remain below $15$\,ms and $2.31$\,ms, respectively. Compared with Dijkstra, \myname{} reduces the average query time by a factor of $79.30$.
\end{abstract}

\section{Introduction}
With the rapid deployment of large-scale satellite constellations~\cite{11008672}, maintaining reliable communication under dynamic inter-satellite link (ISL) failures has become a critical challenge. Fast reroute addresses this issue by rapidly computing and deploying recovery paths according to network states, enabling traffic to be redirected with minimal service interruption~\cite{du2025fast,ji2025regularity}.

One of the technical challenges in fast reroute is the computation of recovery paths~\cite{papan2024new}. Recovery paths determine the alternative routes that need to be activated after link failures. Multiple recovery paths form a fast reroute recovery strategy. When link failures occur, recovery paths must be computed rapidly so that satellites can update their routing strategies in response to topology changes~\cite{guo2025resilience}. The shorter the computation time for recovery paths, the faster satellites can react to link failures, thereby improving network reliability and service continuity.

Recovery path computation can be modeled as a shortest path problem that accounts for link failures and network states to restore connectivity while preserving path quality.

Reactive approaches recompute paths through a centralized SDN controller using algorithms such as Dijkstra~\cite{dijkstra2022note}. Our naive Dijkstra implementation provides shortest paths with $O(N^2)$ time complexity, but requires over 168\,ms for 1600 satellites.

Proactive approaches precompute backup paths to reduce query latency~\cite{11192396}, but incur high initialization costs. Our Yen-based implementation~\cite{yen1971finding} takes over 6 hours for 1296 satellites.

Pruned Searching~\cite{8756109} accelerates queries through preprocessing and graph pruning, yet requires about 17000\,s of precomputation for 1600 satellites in our experiments.

StepClimb~\cite{10436074} focuses on shortest-distance path (SDP) computation within intact MHP regions, but does not explicitly specify a detour strategy for fast rerouting under link failures. We therefore seek a method that explicitly incorporates failure constraints into recovery-path construction while maintaining low precomputation overhead and query latency.

To this end, we propose \myname{}, a fast reroute framework that uses the Phase-Based Fast Rerouting (PB-FRR) algorithm to compute recovery paths in $O(N)$ time. Specifically, PB-FRR uses satellite phase information and link failure states to precompute routing costs and predecessors. Upon receiving a query, it reconstructs the recovery path from these stored entries. Its precomputation time and storage are both $O(N)$. In our experiments, the mean precomputation and query times for each evaluated constellation remain below $0.015$\,s and $0.00231$\,s, respectively.

Experiments across seven constellations under different failure ratios show a mean relative error (MRE) averaging $4.89\%$ relative to Dijkstra's shortest paths. Compared with Dijkstra, \myname{} reduces the average query time by a factor of $79.30$.

Our main contributions are as follows:
\begin{itemize}

    \item We propose \myname{}, a fast reroute framework that separates routing cost precomputation from online path queries to reduce recovery latency.

    \item We design PB-FRR, which exploits satellite phase information and accounts for link failures to compute recovery paths with $O(N)$ time and space complexity.

    \item We evaluate \myname{} against benchmark algorithms across seven constellations, examining path quality, precomputation cost, query latency, and the impact of the failure ratio. The results show that \myname{} achieves an average MRE of $4.89\%$ relative to Dijkstra's shortest paths and reduces the average query time by a factor of $79.30$.
\end{itemize}


The rest of the paper is organized as follows: Section~\ref{section: background} introduces fast reroute and satellite networks. Section~\ref{section: design overview} presents the architecture of \myname{}. 
Section~\ref{section: algorithm} describes PB-FRR algorithm. Section~\ref{section: evaluation} evaluates the path quality and computation cost of \myname{}. Finally, Section~\ref{section: conclusion} concludes the paper and outlines future work.

\section{BACKGROUND} \label{section: background}
\subsection{Fast Reroute}


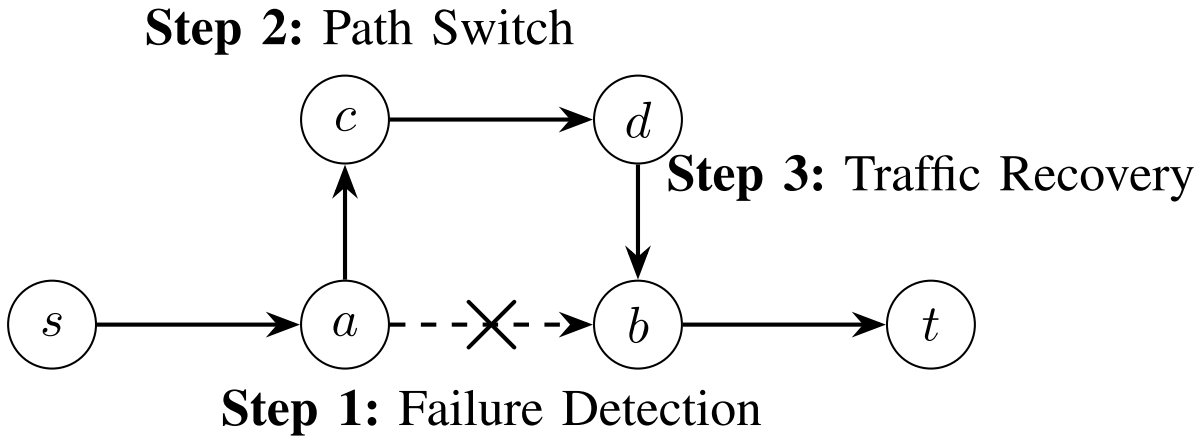
\begin{figure}[!t]
\centering
\resizebox{0.9\linewidth}{!}{%
\begin{tikzpicture}[
    >=Stealth,
    satellite/.style={
        circle,
        draw=black,
        fill=white,
        minimum size=6mm,
        inner sep=0pt,
        font=\normalsize
    },
    pathline/.style={
        thick,
        draw=black
    },
    failed/.style={
        thick,
        dashed,
        draw=black
    },
    annot/.style={
        font=\normalsize
    }
]

\node[satellite] (s) at (0,0) {$s$};
\node[satellite] (a) at (2,0) {$a$};
\node[satellite] (b) at (4,0) {$b$};
\node[satellite] (t) at (6,0) {$t$};

\node[satellite] (c) at (2,1.4) {$c$};
\node[satellite] (d) at (4,1.4) {$d$};

\draw[pathline, ->] (s) -- (a);

\draw[failed, ->] (a) -- (b);

\node[scale=2] at ($(a)!0.5!(b)$) {$\times$};

\draw[pathline, ->] (a) -- (c);
\draw[pathline, ->] (c) -- (d);
\draw[pathline, ->] (d) -- (b);
\draw[pathline, ->] (b) -- (t);

\node[annot] at (3,-0.6)
    {\textbf{Step 1:} Failure Detection};

\node[annot] at (2.1,2.0)
    {\textbf{Step 2:} Path Switch};

\node[annot] at (6,1.0)
    {\textbf{Step 3:} Traffic Recovery};

\end{tikzpicture}%
}

\caption{Fast reroute illustration. The dashed link represents the failed path. After detecting the failure of link $a \rightarrow b$, node $a$ immediately switches traffic to the recovery path $a \rightarrow c \rightarrow d \rightarrow b$, thereby restoring connectivity from $s$ to $t$.}
\label{fig: fast reroute}
\end{figure}

As shown in Fig.~\ref{fig: fast reroute}, Fast Reroute (FRR) restores connectivity after link failures by redirecting traffic through precomputed backup paths or reactively computed alternatives~\cite{alhiyari2025survey}. By reducing recovery latency and service disruption, FRR supports reliable communication and quality of service in large satellite constellations with dynamic topologies.

\subsection{LEO Constellation and Network Topology}
\begin{figure}[h]
    \centering
    \includegraphics[width=0.45\linewidth]{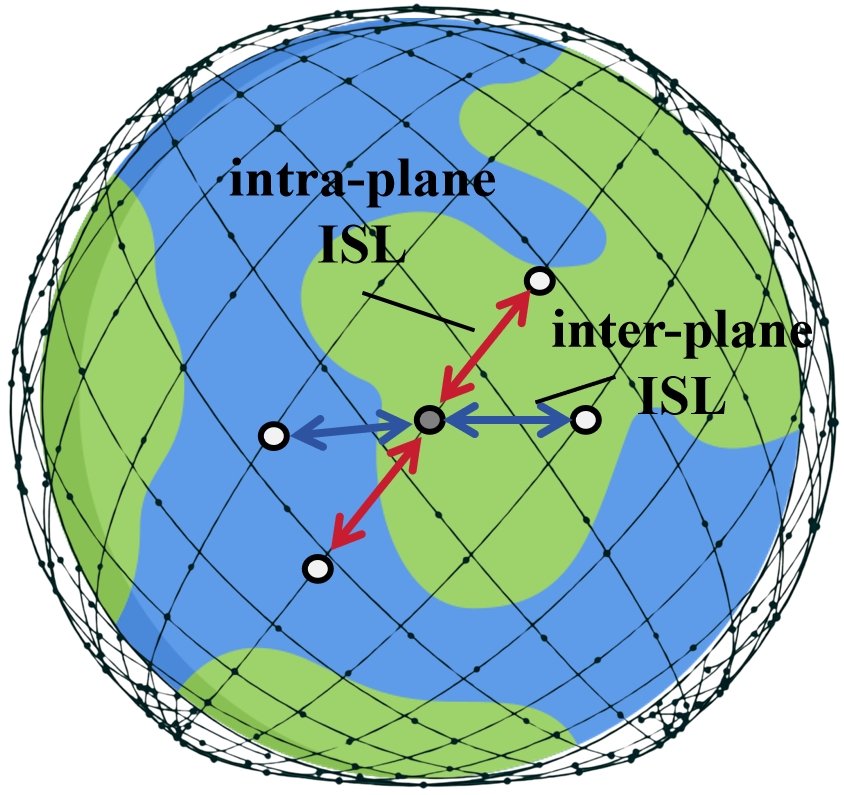}\hfill
    \includegraphics[width=0.40\linewidth]{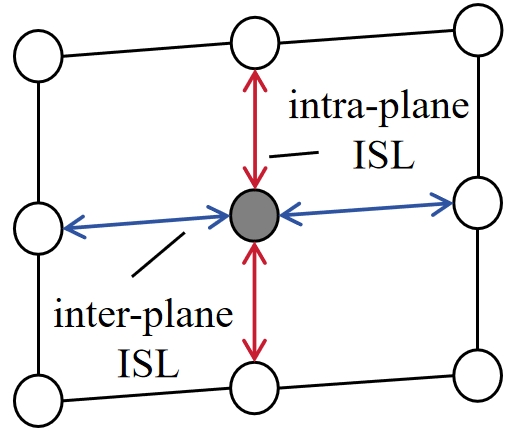}
    \caption{LEO constellation and ISL network topology, where blue lines represent inter-plane ISLs and red lines represent intra-plane ISLs. Under the four-ISL pattern, the network forms a mesh-like topology.}
    \Description{In LEO constellation, ISLs forms a mesh-like network topology. }
    \label{fig: topology}
\end{figure}

We consider a regular Walker-Delta constellation $\alpha:N/P/F$~\cite{10436074} with $N$ satellites at altitude $h_s$ and inclination $\alpha$, arranged in $P$ uniformly spaced orbital planes with $N/P$ satellites per plane. The right ascension of the ascending node (RAAN) separation between adjacent planes is $\Delta\Omega=2\pi/P$, while the intra-plane and inter-plane phase offsets are $\Delta\Phi=2\pi P/N$ and $\Delta f=2\pi F/N$, respectively, where $F\in[0,P-1]$ is the phasing factor. Under the widely adopted four-ISL pattern, each satellite maintains two intra-plane and two inter-plane ISLs during motion using a pointing, acquisition, and tracking (PAT) system~\cite{liu2024pointing}, as shown in Fig.~\ref{fig: topology}.


\subsection{MHP Regions of Satellite} \label{section: MHP}

\begin{figure}[h]
    \centering
    \includegraphics[width=0.6\linewidth]{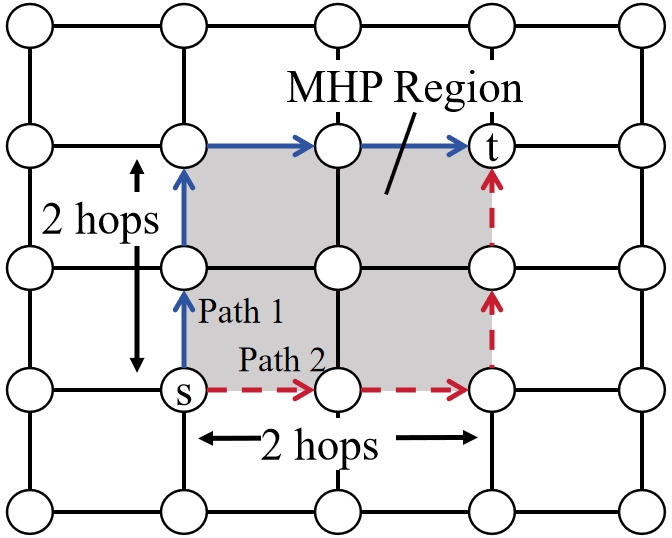}
    \caption{MHP region in the constellation network topology. MHP 1 and MHP 2 denote two minimum-hop paths within the region. All $s$ to $t$ paths in the MHP region have the same hop count of 4.}
    \Description{MHP region.}
    \label{fig: MHP region}
\end{figure}

Under the four-ISL pattern, the satellite network forms a mesh-like topology. As shown in Fig.~\ref{fig: MHP region}, all the minimum hop paths (MHPs) between source satellite $s$ and destination satellite $t$ share the same hop count and together form the minimum hop path (MHP) region~\cite{tian2023improved,chen2021analysis}.
Previous studies~\cite{9681176} have shown that the shortest path in a Walker-Delta constellation lies within the corresponding MHP region. Therefore, this work focuses on computing the shortest recovery path within the MHP region.

\section{DESIGN OVERVIEW} \label{section: design overview}

\subsection{Architecture}
\begin{figure*}[h]
    \centering
    \includegraphics[width=0.9\linewidth]{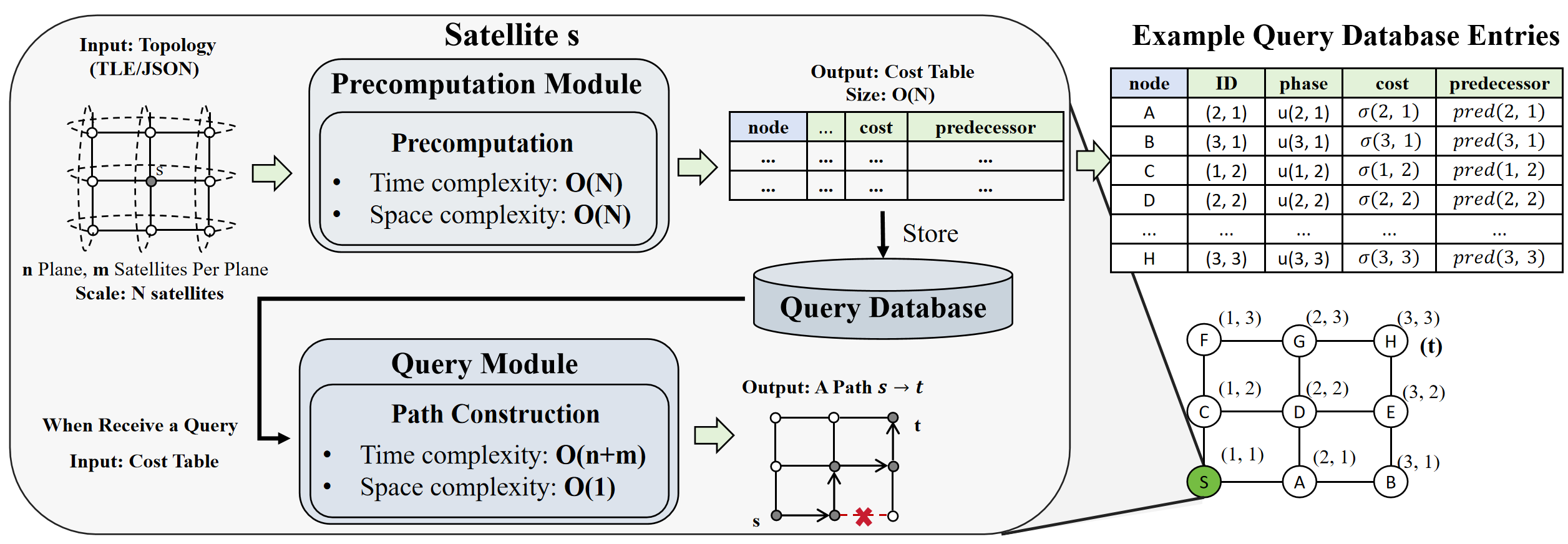}
    \caption{Overview of \myname{}. Given the topology (TLE/JSON), precomputation builds and stores a cost table in the Query Database in $O(N)$ time and space, where $N$ is the number of satellites. The example entries on the right contain each satellite's phase $u(i,j)$, 
    reachable cost $\sigma(i,j)$, and predecessor $pred(i,j)$. Here, $(i,j)$ indexes the orbital plane and intra-plane position relative to $s=(1,1)$. 
    Upon a routing request, the Query Module retrieves the stored costs and predecessors to reconstruct an $s \rightarrow t$ recovery path in $O(n+m)$ time and $O(1)$ auxiliary space.}
    \Description{The overview workflow of our architecture. \myname{} consists of a Precomputation Module and a Query Module deployed on each satellite.}
    \label{fig: overview}
\end{figure*}

As shown in Fig.~\ref{fig: overview}, \myname{} deploys Precomputation and Query Modules on each satellite, connected through a local Query Database. At each time slot or upon receiving a link-failure notification, the Precomputation Module uses a fixed snapshot of the topology (TLE/JSON), satellite phases, and known link failures to update the database. For a source satellite $s$, it visits each of the $N$ satellites once and stores each node's reachable cost $\sigma(i,j)$ and predecessor $pred(i,j)$, requiring $O(N)$ time and storage. The cost records accumulated phase offsets over inter-plane hops, while the predecessor supports path reconstruction; Section~\ref{section: algorithm} details their computation. Upon an $s \rightarrow t$ query, the Query Module retrieves these entries, backtracks from $t$ to $s$, and reverses the resulting path. With $n$ orbital planes and $m$ satellites per plane, reconstruction takes $O(n+m)$ time and $O(1)$ auxiliary space, excluding storage of the returned path. If PB-FRR cannot find a feasible path, \myname{} invokes Dijkstra as a fallback.

\section{ALGORITHM DESIGN} \label{section: algorithm}
This section presents the core technical contribution of Aqua: the Phase-Based Fast Rerouting (PB-FRR) algorithms.
We describe our notation used in this paper in Table.~\ref{tab: notation}. 

\subsection{Problem Formulation}

\begin{table}[h!]

  \begin{center}\footnotesize
    \caption{Terms of Definition.}
    \label{tab: notation}
    \IEEEtablefit{
    \begin{tabular}{|c|l|}
      \hline
      \textbf{Notation} & \textbf{Description}\\
      \hline
      $P(s,t)$ & A path from node $s$ to $t$. \\
      \hline 
      $u(i, j)$ & The phase of the satellite indexed as $(i, j)$. \\
      \hline
      $\sigma(i, j)$ & Minimum accumulated phase offset for entry $(i,j)$. \\
      \hline
      $pred(i, j)$ & Selected entry in the preceding plane. \\
      \hline
      $U$ & The phase of a valley. \\
      \hline
      $N$ & The number of satellites. \\
      \hline
      $n$ & The number of orbits. \\
      \hline
      $m$ & The number of satellites in each orbit. \\
      \hline
      $R_E$ & The Earth's radius. \\
      \hline
      $h_s$ & The satellite altitude. \\
      \hline
      $\alpha$ & The orbital inclination. \\
      \hline
      $\Delta \Phi$ & The phase offset between adjacent intra-plane satellites. \\
      \hline
      $\Delta f$ & The phase offset between adjacent inter-plane satellites. \\
      \hline
      $\Delta \Omega$ & The RAAN difference between adjacent planes. \\
      \hline
    \end{tabular}
    }
  \end{center}
\end{table}



We explore to solve the question: \textbf{Find a path $P(s,t)$ from source $s$ to destination $t$ with minimal computation time under link failures, while keeping the path length as small as possible.}

Here, $s$ and $t$ denote the original source and final destination satellites, respectively. 
\myname{} computes a complete $s \rightarrow t$ recovery path to replace the original route.


Let $\mathcal{P}_R(s,t)$ contain the feasible paths in a fixed MHP region $R$, each with $h$ inter-plane and $v$ intra-plane hops.

By the law of cosines, all intra-plane links have the same length $d^V=\sqrt{2}(R_E+h_s)\sqrt{1-\cos\Delta\Phi}$. Thus, any path $P(s,t)\in\mathcal{P}_R(s,t)$ has length
\begin{equation}
d_{P(s,t)}=\sum_{i=1}^{h}d_i^H+v\,d^V.
\label{eq: s to d dist}
\end{equation}
Since $v\,d^V$ is constant within the region, minimizing path length is equivalent to minimizing the total inter-plane distance.

The inter-plane link length at phase $u$ is~\cite{10436074}:
\begin{equation}
d^H(u)=K\sqrt{A+B\cos(2u+C)},
\label{eq: dh}
\end{equation}
where $K=\sqrt{2}(R_E+h_s)$, $B=\sin^2\alpha\sin^2(\Delta\Omega/2)\geq0$, $C=\Delta f$, and $A$ is a phase-independent geometric constant.
Let $u_i$ be the transmitting satellite's phase at inter-plane hop $i$. Its offset from the nearest valley $U_k=k\pi+\pi/2-C/2$ is
\begin{equation}
\Delta u_i=\min_{k\in\mathbb{Z}}|u_i-U_k|\in[0,\pi/2].
\label{eq: phase offset}
\end{equation}
For this valley, $u_i=U_k\pm\Delta u_i$ and $2U_k+C=(2k+1)\pi$, so $\cos(2u_i+C)=-\cos(2\Delta u_i)$ and
\begin{equation}
d_i^H=K\sqrt{A-B\cos(2\Delta u_i)}.
\label{eq: dh cos}
\end{equation}
Since $B\geq0$ and $\cos(2\Delta u_i)$ decreases on $[0,\pi/2]$, link length is nondecreasing in phase offset. We therefore use the phase-based objective
\begin{equation}
\min_{P(s,t)\in\mathcal{P}_R(s,t)}\sum_{i=1}^{h}\Delta u_i
\label{eq: problem}
\end{equation}
to guide the search for short recovery paths in $R$.

\subsection{PB-FRR Algorithm} 

Following the phase-based objective, PB-FRR uses precomputation and query stages to find short recovery paths. Using the coordinates $(i,j)$ in Fig.~\ref{fig: overview}, we define the reachable cost $\sigma(i,j)$ as the minimum accumulated phase offset over inter-plane hops to satellite $(i,j)$, and $u_k$ as the transmitting satellite's phase at hop $k$.

\begin{equation}
\begin{aligned}
\sigma(i, j) 
&= \min \sum_{k=1}^{i-1} \left| u_k - U_{k} \right| \\
&= \min_{1 \le k \le j} \sigma(i-1, k) + \Delta u,
\end{aligned}
\label{eq: reachable cost express}
\end{equation}



We denote the predecessor of $\sigma(i,j)$ as $pred(i,j)$.
\begin{equation}
\begin{aligned}
    pred(i,j) =  \displaystyle  \arg \min_{1 \le k \le j} \sigma(i-1, k)
\end{aligned}
\end{equation}

\begin{figure*}[h!]
    \centering
    \begin{minipage}[t]{\columnwidth}
        \centering
        \includegraphics[width=0.76\linewidth]{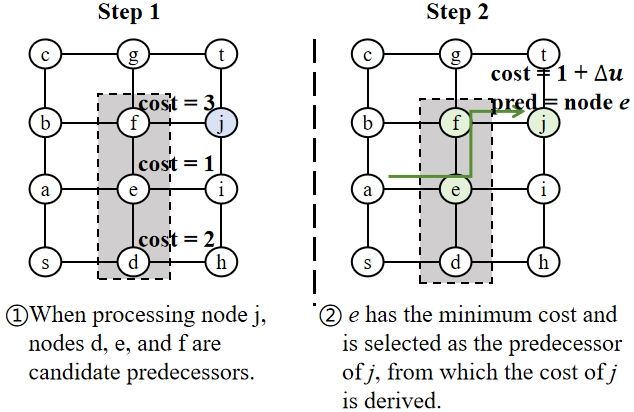}
        \caption{The precomputation stage. Blue nodes denote the nodes currently being processed, green nodes denote the selected path from predecessor to current node, and the gray box highlights candidate nodes.}
        \label{fig: PB-SDP P}
    \end{minipage}\hfill
    \begin{minipage}[t]{\columnwidth}
        \centering
        \includegraphics[width=0.76\linewidth]{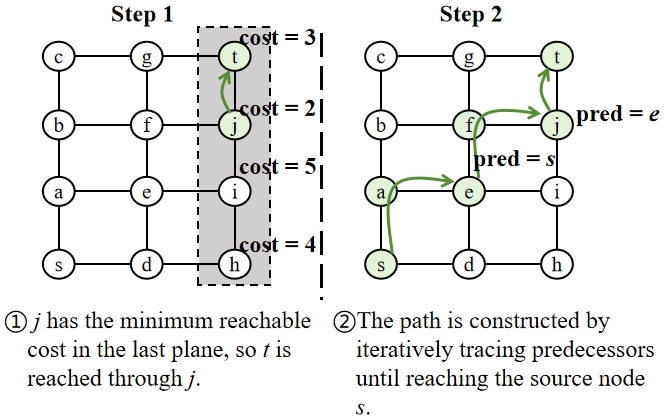}
        \caption{The query stage. Green nodes indicate the selected path, while the gray box highlights candidate nodes. 
        The path is constructed by iteratively tracing predecessors until the source node $s$ is reached.}
        \label{fig: PB-SDP Q}
    \end{minipage}
\end{figure*}

The computation processes of the precomputation and query stages are shown in Fig.~\ref{fig: PB-SDP P} and Fig.~\ref{fig: PB-SDP Q}, respectively.

\begin{figure*}[h!]
    \centering
    \begin{minipage}[t]{\columnwidth}
        \centering
        \includegraphics[width=0.76\linewidth]{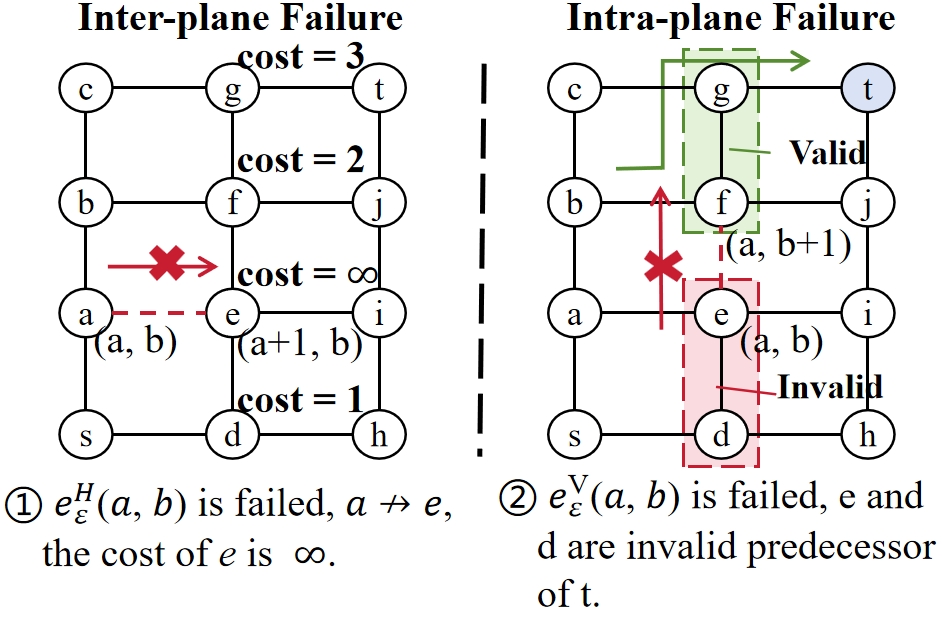}
        \caption{Precomputation under link failures. For an inter-plane ISL failure $e^{H}_{\mathcal{E}}(a,b)$, node $(a+1,b)$ becomes unreachable from $(a,b)$ and $\sigma(a+1,b)=\infty$. For an intra-plane ISL failure $e^V_{\mathcal{E}}(a,b)$, the blue node selects the valid predecessor with the minimum reachable cost from the green-box candidates, while the red-box nodes are invalid.}
        \label{fig: PB-FRR-P}
    \end{minipage}\hfill
    \begin{minipage}[t]{\columnwidth}
        \centering
        \includegraphics[width=0.76\linewidth]{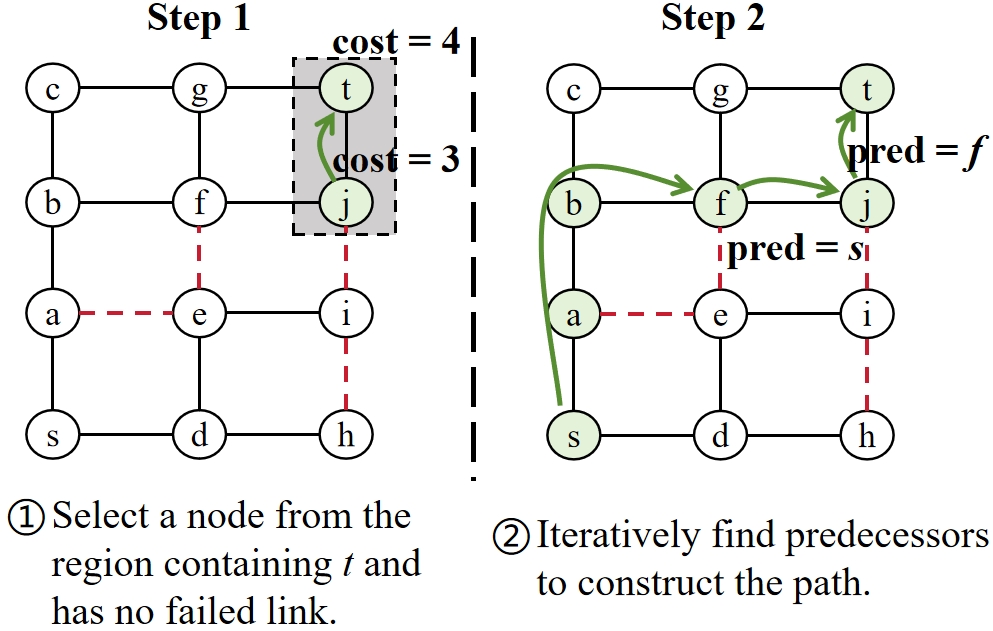}
        \caption{Query stage of PB-FRR. Green nodes indicate the selected path, and the gray box denotes the reachable region in the plane that contains $t$ and is not separated by failed links. By iteratively tracing predecessors, a path $s \rightarrow t$ is constructed.}
        \label{fig: PB-FRR-Q}
    \end{minipage}
\end{figure*}

However, both stages must avoid failed links in $\mathcal{E}=\mathcal{E}^V\cup\mathcal{E}^H$, where $\mathcal{E}^V$ and $\mathcal{E}^H$ denote intra-plane and inter-plane failures, respectively. Figs.~\ref{fig: PB-FRR-P} and~\ref{fig: PB-FRR-Q} illustrate the adjusted precomputation and query procedures.
Consequently, the query stage is adjusted, as illustrated in Fig.~\ref{fig: PB-FRR-Q}.


Now we can illustrate PB-FRR algorithm in Algorithm.~\ref{algorithm: failed precomputation} and Algorithm.~\ref{algorithm: failed query}.

\begin{algorithm}[h!]
\caption{PB-FRR Precomputation Stage}
\begin{algorithmic}[1]

\Require Phase set $u$, valley phase set $\mathcal{U}$, failed ISL sets $\mathcal{E}^H,\mathcal{E}^V$
\Ensure Reachable cost $\sigma$ and predecessor $pred$

\For{$j=1$ to $m$}
    \State $\sigma(1,j)\gets 0$, $pred(1, j) \gets s$, $prefix[j]\gets 1$
\EndFor
\State Set $\sigma(a+1,b)\gets \infty,\ \forall e^H_{\mathcal{E}}(a,b)\in\mathcal{E}^H$

\For{$i=2$ to $n$}
    \For{$j=1$ to $m$}
        \If{$\sigma(i,j)\neq\infty$}
            \State $\Delta u\gets \min_{U\in\mathcal{U}}|u(i-1,j)-U|$
            \State $\sigma(i,j)\gets \sigma(i-1,prefix[j])+\Delta u$
            \State $pred(i,j)\gets prefix[j]$
        \EndIf
        \State $B\gets \max\{b\mid e^V_{\mathcal{E}}(i,b)\in\mathcal{E}^V,\ b<j\}$
        \State $prefix[j]\gets \arg\min_{B<k\le j}\sigma(i,k)$
    \EndFor
\EndFor

\State \Return $\sigma,pred$

\end{algorithmic}
\label{algorithm: failed precomputation}
\end{algorithm}

\begin{algorithm}[h!]
\caption{PB-FRR Query Stage}
\begin{algorithmic}[1]

\Require Reachable cost $\sigma$, predecessor $pred$, failed intra-plane ISL set $\mathcal{E}^V$
\Ensure Path $P(s,t)$

\State $P(s,t)\gets [t]$, $c\gets t$,$i\gets n$, $j\gets m$
\State $B\gets \max\{b\mid e^V_{\mathcal{E}}(n,b)\in\mathcal{E}^V,\ b < m\}$
\State $p\gets \arg\min_{B\le k\le m}\sigma(n,k)$

\While{$c\neq s$}
    \While{$j>p$}
        \State $c\gets$ next intra-orbit satellite
        \State Append $c$ to $P(s,t)$, $j\gets j-1$
    \EndWhile
    \If{$pred(i,j)$ does not exist}
        \State \Return None
    \EndIf
    \State $p\gets pred(i,j)$
    \State $c\gets$ next inter-orbit satellite
    \State Append $c$ to $P(s,t)$, $i\gets i-1$
\EndWhile

\State \Return reverse($P(s,t)$)

\end{algorithmic}
\label{algorithm: failed query}
\end{algorithm}

The boundary $B$ in Algorithm~\ref{algorithm: failed precomputation} is obtained in $O(1)$ time per satellite by maintaining a prefix maximum of failed intra-plane link indices.
Algorithm~\ref{algorithm: failed precomputation} maintains prefix maximum and minimum, requiring $O(N)$ precomputation time and storage. Algorithm~\ref{algorithm: failed query} reconstructs paths in $O(n+m)$ time. Thus, \myname{} computes recovery paths in $O(N)$ time in most cases; when PB-FRR cannot find a feasible path, it invokes Dijkstra, which takes $O(N^2)$ time in our implementation.

\section{EVALUATION} \label{section: evaluation}

\subsection{Evaluation Parameter}
\begin{table}[h]
\centering
\footnotesize
\caption{Evaluation Parameters}
\label{tab: evaluation parameters}
\begin{tabular}{|c|c|}
\hline
\textbf{Parameter} & \textbf{Value} \\ \hline

Operating System & Windows 11 \\ \hline

CPU & AMD Ryzen 9 7940HX \\ \hline

Memory & 16\,GB of DDR5 memory \\ \hline

Programming Language & Python 3.12 \\ \hline


Routing Requests & Every source-destination pair \\ \hline


\end{tabular}
\end{table}

Our experimental parameters are summarized in Table~\ref{tab: evaluation parameters}. All algorithms are evaluated in a single thread. Since satellites can perform precomputation independently in parallel, we report the mean per-satellite precomputation time. Query time is measured from request reception to path return and averaged over all source--destination pairs in each constellation.

$Dataset: $ We evaluate our algorithms on various real-world constellations: Galileo \cite{LUO20214916}, Globalstar \cite{s22155538}, Celestri~\cite{1281968}, Iridium \cite{doi:10.1177/0954410012453678}, Kuiper-\Romannum{2}~\cite{9604973}, Starlink-a \cite{9604973} and Starlink-b \cite{10.1145/3286062.3286075}. All parameters of constellations are listed in Table.~\ref{tab: constellation}. 

\begin{table}[h]
\footnotesize
\setlength{\tabcolsep}{1.2pt}
  \begin{center}
    \caption{Constellations Parameters}
    \label{tab: constellation}
    \IEEEtablefit{
    \begin{tabular}{| c | c | c | c | c | c | c |}
      \hline
      \textbf{Constellation} & \textbf{Satellites} & \textbf{Orbits} & \makecell{\textbf{Satellites} \\ \textbf{ Per Orbit}} & \textbf{Altitude} & \textbf{Inclination} & \makecell{\textbf{Phase} \\ \textbf{Factor}}\\
      \hline

      Galileo &  24 & 3 & 8 & \SI{23222}{\kilo\meter} & \SI{56}{\degree} & 1\\

      Globalstar & 48 & 8 & 6 & \SI{1414}{\kilo\meter} & \SI{52}{\degree} & 1 \\
      
      Celestri & 63 & 7 & 9 & \SI{1400}{\kilo\meter} & \SI{48}{\degree} & 5 \\

      Iridium & 66 & 6 & 11 & \SI{781}{\kilo\meter} & \SI{86.4}{\degree} & 2 \\

      Kuiper-\Romannum{2} & 1296 & 36 & 36 & \SI{610}{\kilo\meter} & \SI{42}{\degree} & 11 \\

      Starlink-a & 1584 & 72 & 22 & \SI{550}{\kilo\meter} & \SI{53}{\degree} & 17\\

      Starlink-b & 1600 & 32 & 50 & \SI{1110}{\kilo\meter} & \SI{53}{\degree} & 5\\
      \hline
    \end{tabular}
    }
  \end{center}
\end{table}

During the evaluations, we implement the following fast rerouting algorithms:
\begin{enumerate}
    \item Pruned Searching~\cite{8756109}: This method exploits pruned searching to quickly compute recovery paths upon link failures.
    \item ReWeave~\cite{11192396}: This method computes $k$ shortest backup path by Yen's algorithm~\cite{yen1971finding}. In this work, we set $k=2$.
    \item Dijkstra~\cite{dijkstra2022note}: This method exploits naive Dijkstra shortest path algorithm when the graph changes.
\end{enumerate}

\subsection{Overall Performance}
\begin{table}[h]
\centering
\footnotesize
\caption{\myname{} Average Precomputation Time Comparison Under $\beta = 0, 0.01, 0.05,$ and $0.1$}
\IEEEtablefit{
\begin{tabular}{|l|c||c|c|}
\hline
\multirow{2}{*}{Constellation}
& \multicolumn{1}{c||}{Our Methods}
& \multicolumn{2}{c|}{Compared Algorithms} \\
\cline{2-4}
& \multicolumn{1}{c||}{\myname}
& \multicolumn{1}{c|}{\makecell{Pruned\\Searching}}
& ReWeave \\
\hline
Galileo   & 0.0002s & 2.16s & 0.2358s \\
Globalstar& 0.0004s & 2.35s & 1.9781s  \\
Celestri  & 0.0017s & 2.61s & 4.9314s  \\
Iridium   & 0.0014s & 2.84s & 6.2569s \\
Kuiper-\Romannum{2} & 0.0106s & 3062.01s & NA \\
Starlink-a& 0.0135s & 12595.80s & NA   \\
Starlink-b& 0.0145s & 17544.94s & NA    \\
\hline
\multicolumn{2}{|c||}{\textbf{Speedup}}
& \textbf{785170.62$\times$} & \textbf{NA} \\
\hline
\end{tabular}
}
\label{tab: PT time comparison}
\end{table}

\begin{table}[h]
\centering
\footnotesize
\caption{\myname{} Average Query Time Comparison Under $\beta = 0, 0.01, 0.05,$ and $0.1$}
\IEEEtablefit{
\begin{tabular}{|l|c||c|c|}
\hline
\multirow{2}{*}{Constellation}
& \multicolumn{1}{c||}{Our Methods}
& \multicolumn{2}{c|}{Compared Algorithms} \\
\cline{2-4}
& \multicolumn{1}{c||}{\myname}
& \multicolumn{1}{c|}{\makecell{Pruned\\Searching}}
& Dijkstra \\
\hline
Galileo   & 0.037ms & 0.051ms & 0.138ms \\
Globalstar& 0.051ms & 0.113ms & 0.332ms \\
Celestri  & 0.056ms & 0.136ms & 0.428ms \\
Iridium   & 0.053ms & 0.125ms & 0.481ms \\
Kuiper-\Romannum{2} & 1.065ms & 26.608ms & 101.324ms \\
Starlink-a& 2.302ms & 49.786ms & 145.959ms \\
Starlink-b& 1.695ms & 61.523ms & 168.398ms \\
\hline
\multicolumn{2}{|c||}{\textbf{Speedup}}
& \textbf{26.31 $\times$} & \textbf{79.30 $\times$} \\
\hline
\end{tabular}
}
\label{tab: QT time comparison}
\end{table}

We evaluate the results obtained by \myname{}, measuring precomputation and query times for recovery path computation under different link failure ratios $\beta$. Table~\ref{tab: PT time comparison} reports the average precomputation time, and Table~\ref{tab: QT time comparison} reports the average real-time query time. NA indicates that precomputation takes more than 6 hours.

For $\beta\in\{0,0.01,0.05,0.1\}$, \myname{} averages below $0.02$\,s for precomputation and about $2$\,ms per query, even on 1,600-satellite Starlink-b. Based on mean times across constellations, it achieves a $785170.62\times$ precomputation speedup over Pruned Searching and query speedups of $26.31\times$ and $79.30\times$ over Pruned Searching and Dijkstra, respectively. ReWeave requires over 6 hours to initialize large constellations.

\subsection{Path Quality}
We evaluate path quality using the mean relative error (MRE):
\begin{equation}
\mathrm{MRE}
=
\frac{1}{|\mathcal{Q}|}
\sum_{(s,t)\in\mathcal{Q}}
\frac{|d_{\mathrm{alg}}(s,t)-d_{\mathrm{Dijkstra}}(s,t)|}
{d_{\mathrm{Dijkstra}}(s,t)},
\end{equation}
where $\mathcal{Q}$ contains the evaluated node pairs, and $d_{\mathrm{alg}}$ and $d_{\mathrm{Dijkstra}}$ denote the PB-FRR path distance and Dijkstra's shortest-path distance, respectively.

Table~\ref{tab: PB-FRR path length} reports results for $\beta\in\{0,0.01,0.05,0.1\}$, with an average MRE of $4.89\%$. Some MRE reductions may result from Dijkstra fallback.
\begin{table}[h]
  \begin{center}
    \caption{MRE of PB-FRR in Different Failure Rate $\beta$}
    \label{tab: PB-FRR path length}
    \footnotesize
    \setlength{\tabcolsep}{5pt}
    \IEEEtablefit{
    \begin{tabular}{l|c c c c}
      \hline
      \textbf{Constellation} & $\beta=0$ & $\beta=0.01$ & $\beta=0.05$ & $\beta=0.1$ \\
      \hline
      \textbf{Galileo} & 0.0000 & 0.0000 & 0.0331 & 0.0512 \\
      \textbf{Globalstar} & 0.0000 & 0.0000 & 0.0264 & 0.1055 \\
      \textbf{Celestri} & 0.0044 & 0.0440 & 0.0880 & 0.1073 \\
      \textbf{Iridium} & 0.0103 & 0.0219 & 0.0773 & 0.1404 \\
      \textbf{Kuiper-\Romannum{2}} & 0.0027 & 0.0623 & 0.1254 & 0.0905 \\
      \textbf{Starlink-a} & 0.0037 & 0.0635 & 0.0510 & 0.0055 \\
      \textbf{Starlink-b} & 0.0028 & 0.0564 & 0.1370 & 0.0583 \\
      \hline
    \end{tabular}
    }
  \end{center}
\end{table}

\subsection{Impact of Failure Ratio on Computation Time}

\begin{figure}[h]
    \centering
    \begin{subfigure}{0.48\linewidth}
        \includegraphics[width=\linewidth]{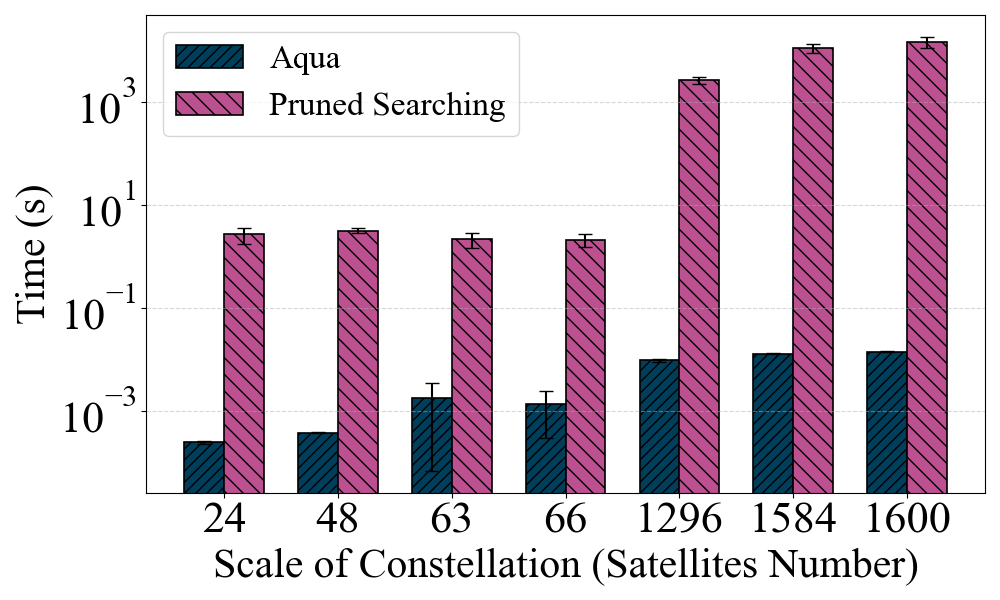}
        \caption{$\beta = 0.01$}
    \end{subfigure}\hfill
    \begin{subfigure}{0.48\linewidth}
        \includegraphics[width=\linewidth]{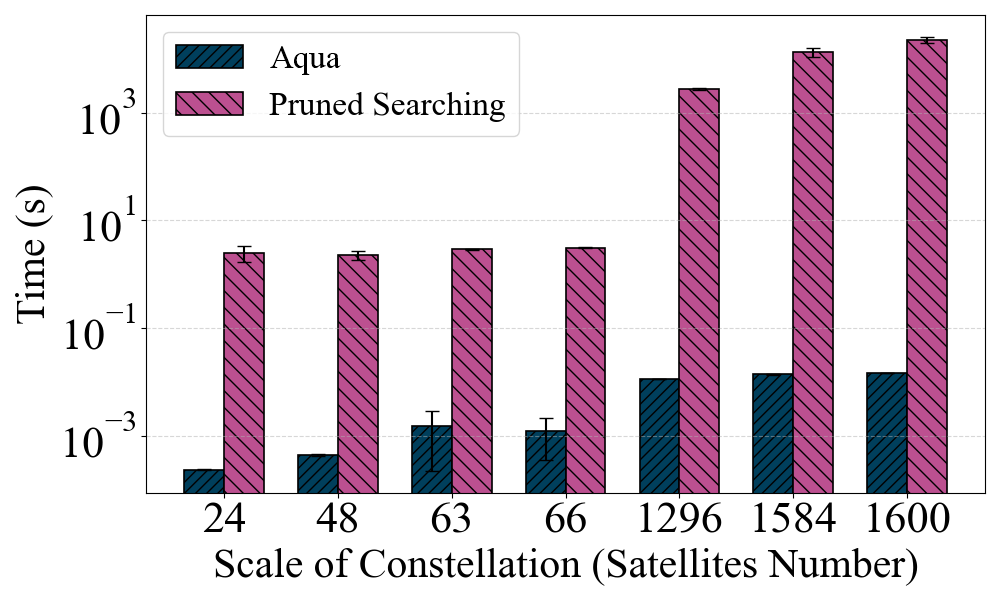}
        \caption{$\beta = 0.1$}
    \end{subfigure}
    \caption{Precomputation time comparison between \myname{} and Pruned Searching at failure ratios $\beta=0.01$ and $0.1$.}
    \label{fig: PT comparison}
\end{figure}

\begin{figure}[h]
    \centering
    \begin{subfigure}{0.48\linewidth}
        \includegraphics[width=\linewidth]{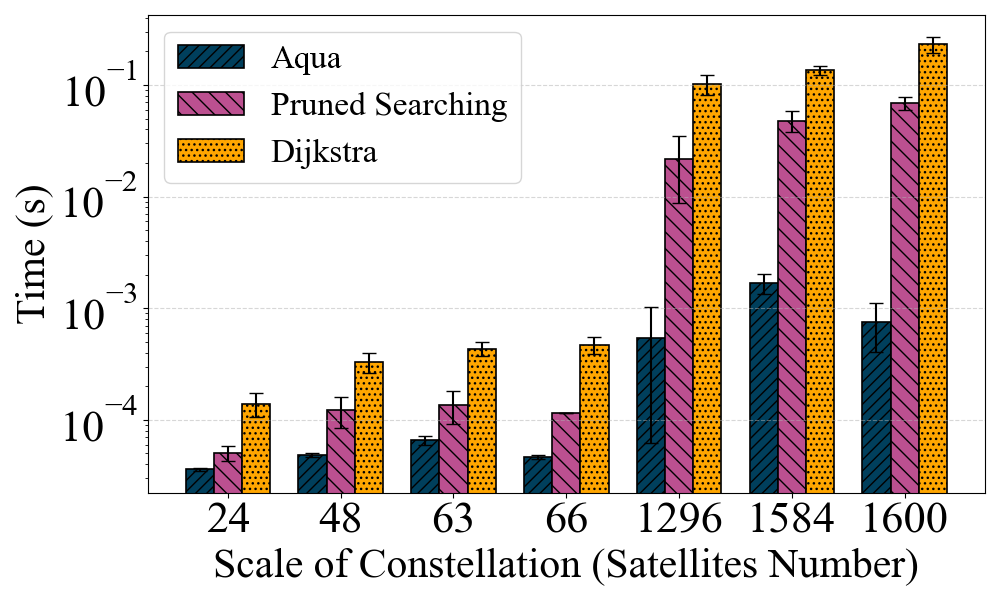}
        \caption{$\beta = 0.01$}
    \end{subfigure}\hfill
    \begin{subfigure}{0.48\linewidth}
        \includegraphics[width=\linewidth]{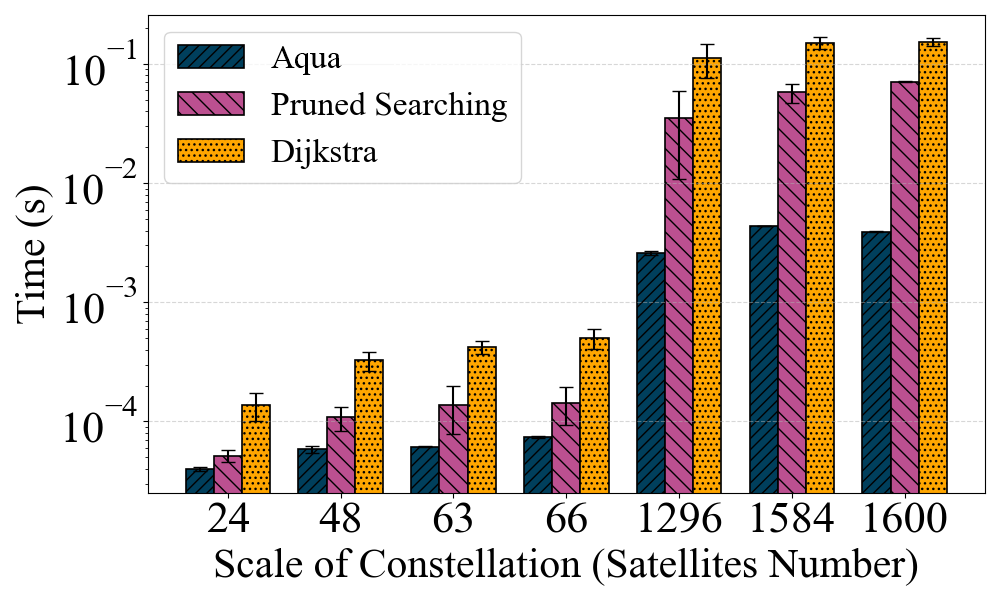}
        \caption{$\beta = 0.1$}
    \end{subfigure}
    \caption{Query time comparison among \myname{}, Pruned Searching, and Dijkstra at failure ratios $\beta=0.01$ and $0.1$.}
    \label{fig: QT comparison}
\end{figure}

As shown in Fig.~\ref{fig: PT comparison}, precomputation time remains relatively stable across $\beta$, since PB-FRR maintains $O(N)$ time complexity regardless of the number of failed links. The increase in query time in Fig.~\ref{fig: QT comparison} is due to occasional Dijkstra fallback: if PB-FRR cannot find a feasible path, \myname{} invokes Dijkstra. These cases are rare, but become more likely as $\beta$ increases, raising the average query time.


\section{CONCLUSION} \label{section: conclusion}
In this paper, we propose \myname{}, a fast reroute framework with $O(N)$ recovery-path computation.
Across seven constellations, it achieves $4.89\%$ average MRE and a $79.30\times$ average query speedup relative to Dijkstra, with mean precomputation and query times below $15$\,ms and $2.31$\,ms, respectively.
Future work will extend it to traffic engineering using network-wide state synchronization and traffic-aware routing.

\bibliographystyle{IEEEtran}
\bibliography{my}

\end{document}